\documentclass[final,5p,times,twocolumn,nopreprintline]{elsarticle}
\usepackage{amsmath,slashed,booktabs,dsfont}
\usepackage{graphicx,graphics}
\usepackage{dcolumn}
\usepackage[hyperfootnotes=false]{hyperref}
\usepackage{xspace}
\usepackage{color}
\usepackage{balance}
\usepackage{multirow}
\usepackage{multicol}
\usepackage{orcidlink}

\usepackage{fancyhdr}
\fancypagestyle{firstpage}{%
	
	\lhead{}
	\rhead{}
}
\newcommand{\GeV}{\,\text{GeV}}
\newcommand{\MeV}{\,\text{MeV}}

\newcommand{\diff}{\text{d}}
\newcommand{\Mpi}{M_\pi}

\newcommand{\Mcal}{\mathcal{M}}
\newcommand{\Fcal}{\mathcal{F}}
\newcommand{\bg}{\mathrm{B}}
\newcommand{\res}{\mathrm{R}}
\newcommand{\ch}{\mathrm{C}}

\newcommand{\disc}{\text{disc}\,}

\allowdisplaybreaks[1]

\begin{document}

\renewcommand{\theequation}{\arabic{equation}}

\begin{frontmatter}
 
\title{Inelastic effects in $e^+e^-\to\pi^+\pi^-$ and implications for hadronic vacuum polarization}

\author[Bonn]{George Chanturia\,\orcidlink{0000-0002-3706-7247}}
\author[Bonn]{Leon A.~Heuser\,\orcidlink{0009-0006-0410-6269}}
\author[Julich]{Christoph Hanhart\,\orcidlink{0000-0002-3509-2473}}
\author[Bern]{Martin Hoferichter\,\orcidlink{0000-0003-1113-9377}}
\author[Bonn]{Bastian Kubis\,\orcidlink{0000-0002-1541-6581}}

\address[Bonn]{Helmholtz-Institut f\"ur Strahlen- und Kernphysik, Bethe Center for Theoretical Physics,
and Cluster of Excellence ``Color meets Flavor,'' Universit\"at Bonn, 53115~Bonn, Germany}
\address[Julich]{Forschungszentrum J\"ulich, Institute for Advanced Simulation and Cluster of Excellence ``Color meets Flavor,''  52425 J\"ulich, Germany}
\address[Bern]{Albert Einstein Center for Fundamental Physics, Institute for Theoretical Physics, University of Bern, Sidlerstrasse 5, 3012 Bern, Switzerland}

\begin{abstract}
Tensions among measurements of the $e^+e^-\to\pi^+\pi^-$ cross section currently prevent a data-driven evaluation of the hadronic-vacuum-polarization contribution to the anomalous magnetic moment of the muon at the level of precision required by experiment. Based on the observation that the resulting differences in the pion vector form factor arise primarily in the inelastic contribution not related to $\pi\pi$ rescattering effects, we develop a coupled-channel formalism that allows one to describe $e^+e^-\to\big\{\pi\pi, 4\pi, K \bar K, \eta\pi\pi, \pi K\bar K\big\}$ in a unified manner, while ensuring consistency with analyticity and unitarity constraints as well as the $\pi\pi$ scattering phase shift. We perform a comprehensive analysis of the data sets for all exclusive channels, to assess the performance of the formalism to describe multiple channels as well as the consistency of the different high-precision $\pi\pi$ data sets with the data for the inelastic channels. We find that the inelastic data imply a preference for larger $e^+e^-\to\pi^+\pi^-$ cross sections,
favoring the CMD-3 data set and inducing an upward pull in the case of the KLOE measurements. We outline future improvements in the coupled-channel formalism to further corroborate these observations and render the conclusions for the consistency of the $e^+e^-\to\pi^+\pi^-$ cross sections with inelastic data more robust.
\end{abstract}

\end{frontmatter}

\thispagestyle{firstpage}

\section{Introduction}

After the final report from the Fermilab E989 experiment, the anomalous magnetic moment of the muon $a_\mu$ is known with a precision of $124\,\text{ppb}$~\cite{Muong-2:2025xyk,Muong-2:2026qnz,Muong-2:2023cdq,Muong-2:2024hpx,Muong-2:2021ojo,Muong-2:2021vma,Muong-2:2021ovs,Muong-2:2021xzz,Muong-2:2006rrc}
\begin{equation}
 a_\mu^\text{exp}=116\, 592\, 071.5(14.5)\times 10^{-11}\,,
\end{equation}
yet the sensitivity with which physics beyond the Standard Model can be probed is limited by the precision of the theoretical prediction~\cite{Aoyama:2020ynm,Aliberti:2025beg,Hertzog:2025ssc,Aoyama:2012wk,Volkov:2019phy,Volkov:2024yzc,Aoyama:2024aly,Parker:2018vye,Morel:2020dww,Fan:2022eto,Czarnecki:2002nt,Gnendiger:2013pva,Ludtke:2024ase,Hoferichter:2025yih,RBC:2018dos,Giusti:2019xct,Borsanyi:2020mff,Lehner:2020crt,Wang:2022lkq,Aubin:2022hgm,Ce:2022kxy,ExtendedTwistedMass:2022jpw,RBC:2023pvn,Kuberski:2024bcj,Boccaletti:2024guq,Spiegel:2024dec,RBC:2024fic,Djukanovic:2024cmq,ExtendedTwistedMass:2024nyi,MILC:2024ryz,FermilabLatticeHPQCD:2024ppc,Keshavarzi:2019abf,DiLuzio:2024sps,Kurz:2014wya,Colangelo:2015ama,Masjuan:2017tvw,Colangelo:2017qdm,Colangelo:2017fiz,Hoferichter:2018dmo,Hoferichter:2018kwz,Eichmann:2019tjk,Bijnens:2019ghy,Leutgeb:2019gbz,Cappiello:2019hwh,Masjuan:2020jsf,Bijnens:2020xnl,Bijnens:2021jqo,Danilkin:2021icn,Stamen:2022uqh,Leutgeb:2022lqw,Hoferichter:2023tgp,Hoferichter:2024fsj,Estrada:2024cfy,Deineka:2024mzt,Eichmann:2024glq,Bijnens:2024jgh,Hoferichter:2024vbu,Hoferichter:2024bae,Holz:2024lom,Holz:2024diw,Cappiello:2025fyf,Colangelo:2014qya,Blum:2019ugy,Chao:2021tvp,Chao:2022xzg,Blum:2023vlm,Fodor:2024jyn}, which lags behind experiment by a factor of four. The biggest roadblock, at present, concerns hadronic vacuum polarization (HVP). In fact, the final recommendation from Ref.~\cite{Aliberti:2025beg} relies on lattice QCD for the crucial leading-order (LO) HVP contribution, while the use of data-driven evaluations was halted until tensions in the data base are better understood. In principle, the $e^+e^-\to\text{hadrons}$ cross section at all energies contributes via the master formula~\cite{Bouchiat:1961lbg,Brodsky:1967sr} 
\begin{align}\label{eq:hvp-dr}
	a_\mu^\text{HVP,\, LO} &= \left(\frac{\alpha m_\mu}{3\pi}\right)^2 \int_{s_\text{thr}}^{\infty} \frac{\diff s}{s^2}\, \hat{K}(s)\, R(s) \, ,\notag\\
R(s) &= \frac{\sigma[e^+e^- \to \text{hadrons}(+\gamma)]}{\sigma_0}\,,\quad\sigma_0=\frac{4\pi\alpha^2}{3s}\,,
\end{align}
but the kernel function $\hat K(s)$ strongly emphasizes the cross section at low energies, so that the bulk of the integral arises from the $e^+e^-\to\pi^+\pi^-$ process, which apart from the radiative channel $e^+e^-\to\pi^0\gamma$ (setting $s_\text{thr}=M_{\pi^0}^2$) yields the lowest-lying contribution and is further enhanced by the $\rho(770)$ resonance. A precise determination of $a_\mu^\text{HVP,\, LO}$ therefore crucially relies on precision measurements of the pion vector form factor (VFF) $F_\pi^V(s)$, which is related to the cross section via
\begin{equation}
\label{cross_section}
	\sigma_{e^+e^- \to \pi^+\pi^-}(s) =
	\frac{\pi \alpha^2}{3s}
	\big[\sigma_\pi(s)\big]^{3}
	\big|F_{\pi}^V(s)\big|^2\,,
\end{equation}
with $\sigma_\pi(s)=\sqrt{1 - 4\Mpi^2/s}$. The relation~\eqref{cross_section} only holds true at LO in the fine-structure constant $\alpha=e^2/(4\pi)$, and indeed the role of radiative corrections in the tensions among $\pi\pi$ cross section measurements is currently under intense scrutiny~\cite{Campanario:2019mjh,Ignatov:2022iou,Colangelo:2022lzg,Abbiendi:2022liz,BaBar:2023xiy,Budassi:2024whw,Aliberti:2024fpq,Fang:2025mhn,Budassi:2026lmr,PetitRosas:2026iuq,CarloniCalame:2026vfc,CarloniCalame:2026gdm,Fang:2026naz,Delorme:2026qbm}. While hadronic $\tau$ decays offer a potential alternative to $e^+e^-$ data if the isospin-breaking corrections can be controlled~\cite{Alemany:1997tn,Davier:2023fpl,Castro:2024prg,Hoferichter:2023sli,Colangelo:2025iad,Colangelo:2025ivq,Cirigliano:2026ios,Bruno:2026yba}, it remains of the highest priority to shed light on the tensions among the
SND~\cite{Achasov:2005rg,Achasov:2006vp,SND:2020nwa}, CMD-2~\cite{CMD-2:2001ski,CMD-2:2003gqi,CMD-2:2006gxt,Aulchenko:2006dxz}, BESIII~\cite{BESIII:2015equ}, CLEO~\cite{Xiao:2017dqv},
BaBar~\cite{BaBar:2009wpw,BaBar:2012bdw}, KLOE~\cite{KLOE:2008fmq,KLOE:2010qei,KLOE:2012anl,KLOE-2:2017fda}, and CMD-3~\cite{CMD-3:2023alj,CMD-3:2023rfe} measurements of the pion VFF via $e^+e^-\to\pi^+\pi^-$, especially the high-precision results from BaBar, CMD-3, and KLOE.

The origin of the differences among the experiments can be dissected using dispersive representations of the pion VFF~\cite{DeTroconiz:2001rip,Leutwyler:2002hm,Colangelo:2003yw,deTroconiz:2004yzs,Ananthanarayan:2011xt,Ananthanarayan:2013zua,Ananthanarayan:2016mns,Hoferichter:2016duk,Hanhart:2016pcd,Colangelo:2018mtw,Colangelo:2020lcg,Colangelo:2021moe,Colangelo:2022prz,Stoffer:2023gba,RuizArriola:2024gwb,Leplumey:2025kvv}, which exploit the strong constraints from analyticity and unitarity on the elastic rescattering of $\pi\pi$ intermediate states. In practice, this relation to the $P$-wave $\pi\pi$ phase shift~\cite{Roy:1971tc,Ananthanarayan:2000ht,Caprini:2011ky} applies up to about the $\pi\omega$ threshold close to $1\GeV$~\cite{Lukaszuk:1973jd,Eidelman:2003uh}, above which also other intermediate states such as $4\pi$ besides the $\pi\omega$ clustering, $K\bar K$, $\eta\pi\pi$,  and $\pi K\bar K$ soon become relevant. Following the observation from Ref.~\cite{Stoffer:2023gba} that the differences among the VFF data sets can be traced back primarily to the inelastic part of the dispersive representation, e.g., in terms of a conformal expansion, a global analysis of exclusive data for the inelastic channels thus has the potential to discriminate among the $\pi\pi$ data sets. In this Letter, we present such an analysis.

First, we need a coupled-channel formalism that is consistent with analyticity, unitarity, and the constraints from the elastic $\pi\pi$ phase shift, yet flexible enough to accommodate the multitude of hadronic channels necessary for a precision study that includes the $\rho'\equiv\rho(1450)$ and $\rho''\equiv\rho(1700)$ resonance region. Such a framework can be established based on the two-potential formalism~\cite{Nakano:1982bc,Hanhart:2012wi,Ropertz:2018stk,VonDetten:2021rax,Chanturia:2022rcz,Holz:2022hwz,Heuser:2024biq,Noel:2024ops,Chanturia:2026dhw,Chanturia:2026long}, whose key aspects are summarized in Sec.~\ref{sec:coupled}.
The fitting strategy adopted to handle a large number of data points and the sizable parameter space  is described in Sec.~\ref{sec:fit}, leading to the fit results summarized in Sec.~\ref{sec:fit_results} and enabling the detailed
study of the consequences for the HVP contribution to $a_\mu$ presented in Sec.~\ref{sec:amu}. Our conclusions are summarized in Sec.~\ref{sec:conclusions}.

\section{Coupled-channel formalism}
\label{sec:coupled}

Our analysis is based on the two-potential formalism~\cite{Nakano:1982bc,Hanhart:2012wi}, whose main features can be summarized as follows. The full scattering amplitude $\Mcal(s)$ is decomposed into a background and a resonance contribution according to
\begin{equation}
	\Mcal(s)_{ab} = \Mcal_\bg(s)_{ab} + \Mcal_\res(s)_{ab} \, ,
\end{equation}
all of which carry channel indices $a$, $b$. The main inelastic effects are assumed to proceed via resonances, e.g., the $\rho'$ and $\rho''$ in the present case, while background contributions are required for a precision analysis of the entire multi-channel system. The amplitudes are obtained via the solution of a Lippmann--Schwinger equation, with underlying potentials $V_{\bg,\res}$ defined as a polynomial or bare resonance poles, respectively. This construction implements the phenomenologically successful picture of an isobar model~\cite{Battaglieri:2014gca}, but in such a way that unitarity and analyticity of the amplitudes are maintained. In particular, the discontinuity relations
\begin{align}
\label{unitarity}
 \disc \Mcal_{ba}(s) &= 2i \sum_c \Mcal_{cb}^*(s) \rho_c(s) \Mcal_{ca}(s)\,,\notag\\
 \disc\Fcal_b(s)
	&= 2i \sum_c\Mcal_{cb}^*(s) \rho_c(s) \Fcal_c(s) \,,
\end{align}
for amplitudes $\Mcal(s)$ and form factors $\Fcal(s)$, involving phase-space factors $\rho_c(s)$ are fulfilled by construction. The concrete implementation accounts for the angular-momentum barriers (as well as their taming in the asymptotic limit) in terms of self energies derived from dispersive integrals of the phase-space factors. For the current application, we are interested in inelastic contributions to $e^+e^-\to\pi\pi$, obtained via the pion VFF as the $a=\pi\pi$ entry of $\Fcal(s)$. We include all inelastic channels that play a role in the $\rho'$, $\rho''$ region, starting from $\pi\omega$ as the first manifestation of inelastic effect from the $4\pi$ channel. Non-$\pi\omega$ inelasticities from $4\pi$ are described via $a_1\pi$~\cite{Kozyrev:2019ial}, requiring two channels because two independent helicity amplitudes can contribute. Further, we include $K\bar K$, $\eta\pi\pi$, and $\pi K\bar K$, the latter two approximated by a clustering into $\pi\pi\simeq \rho$ and $K\pi\simeq K^*$. In all cases, the effects of resonant states are described via appropriate spectral functions~\cite{Kallen:1952zz,Lehmann:1954xi,Lomon:2012pn,Moussallam:2013una,Zanke:2021wiq,Crivellin:2022gfu}, e.g., in the case of $a_1\to3\pi$ constrained by the $\tau\to 3\pi\nu_\tau$ spectrum from ALEPH~\cite{Davier:2013sfa}.

A detailed description of the formalism is provided in Ref.~\cite{Chanturia:2026long}; here, we emphasize one important assumption in the parameterization of $\Mcal(s)$. In general, the scattering amplitude can and will display left-hand singularities, as required by unitarity cuts from crossed channels, and at some level of precision left-hand cuts (LHCs) must be included in the parameterization. Form factors, however, are free of LHCs, and the general solution of the unitarity relation~\eqref{unitarity} that ensures their absence amounts to a coupled-channel Muskhelishvili--Omn\`es (MO) problem~\cite{Omnes:1958hv, muskhelishvili1953singular}. Even in the two-channel case there is no closed-form solution, and a numerical approach~\cite{Donoghue:1990xh} leads to a substantial increase in complexity. For practical applications
solutions via a singular value decomposition of the discretized integral equation~\cite{Moussallam:1999aq} have proved
most efficient~\cite{Hoferichter:2012wf,Ropertz:2018stk}, but a possible extension to $n_C=7$ channels, combined with the requirements for an efficient fitting procedure in a high-dimensional parameter space, poses a challenging task that we leave for future work. Instead, we restrict the  parameterizations of $\Mcal(s)$ in such a way that LHCs are excluded from the start, limiting the precision that can be achieved in the data comparison, but enabling a first phenomenological analysis that does not require the full solution of an $n_C=7$ MO problem.

\section{Fit strategy}
\label{sec:fit}

\begin{table}[t!]
  \centering
  \renewcommand{\arraystretch}{1.3}
  \scalebox{0.875}{
  \begin{tabular}{l l l l c}
    \toprule
    Channel & Data set & Process & $N_\text{data}$ & $\sqrt{s}$ \\
    \midrule
    \multirow{3}{*}{$\pi\pi$}
      & BaBar~\cite{BaBar:2012bdw}       & $e^+e^-\to\pi^+\pi^-$ & 337 & $0.30$--$2.95$   \\
      & KLOE~\cite{KLOE-2:2017fda} & $e^+e^-\to\pi^+\pi^-$ & 193 & $0.32$--$0.97$ \\
      & CMD-3~\cite{CMD-3:2023alj}       & $e^+e^-\to\pi^+\pi^-$ & 209 & $0.33$--$1.20$   \\
    \cmidrule(lr){1-5}
    \multirow{4}{*}{$\pi\omega$}
      & BaBar~\cite{BaBar:2017zmc}       & $e^+e^-\to\pi^0\omega$ & 40 & $0.92$--$2.50$ \\
      & CMD-2~\cite{CMD-2:2003bgh}       & $e^+e^-\to\pi^0\omega$ & 25 & $0.94$--$1.38$ \\
      & SND~\cite{Achasov:2000wy, Achasov:2016zvn}        & $e^+e^-\to\pi^0\omega$ & $79$ & $0.92$--$2.00$   \\
      & NA60~\cite{NA60:2016nad,NA60:2009una}         & $\omega\to\pi^0\ell^+\ell^-$ & $43$ & $0.21$--$0.63$ \\
    \cmidrule(lr){1-5}
    \multirow{1}{*}{$4\pi$}
      & BaBar~\cite{BaBar:2017zmc}       & $e^+e^-\to4\pi$ & 96 & $0.61$--$2.99$ \\
    \cmidrule(lr){1-5}
    \multirow{2}{*}{$K\bar{K}$}
      & BaBar~\cite{BaBar:2018qry}       & $\tau\to K\bar K\nu_\tau$    & 15 & $1.00$--$1.60$ \\
      & Stamen et al.\ ~\cite{Stamen:2022uqh} & DR & 60 & $0.00$--$0.98$          \\
    \cmidrule(lr){1-5}
    \multirow{3}{*}{$\eta\pi\pi$}
      & BaBar ~\cite{BaBar:2007qju}       & $e^+e^-\to\eta\pi^+\pi^-$ & 35 & $1.07$--$2.92$    \\
      & CMD-2 ~\cite{CMD-2:2000mlo}       & $e^+e^-\to\eta\pi^+\pi^-$ & 6 & $1.28$--$1.38$ \\
      & SND ~\cite{SND:2014rfi}           & $e^+e^-\to\eta\pi^+\pi^-$ & 33 & $1.23$--$2.00$ \\
    \cmidrule(lr){1-5}
    $\pi K\bar{K}$
      & BaBar ~\cite{BaBar:2007ceh}       & $e^+e^-\to\pi K\bar K$ & 48 & $1.41$--$3.00$    \\
    \bottomrule
  \end{tabular}}
    \caption{Data sets included in the global fit, including number of data points $N_\text{data}$ and energy range in $\sqrt{s}$ (in GeV). The latter
           refers to the center-of-mass energy for the $e^+e^-$ processes and to the invariant
           mass of the dilepton or hadronic system in the decay processes. For the $K\bar K$ channel, the dispersive analysis (DR) from Ref.~\cite{Stamen:2022uqh} is used as additional input. For KLOE~\cite{KLOE-2:2017fda} two data points are removed in accordance with Ref.~\cite{Colangelo:2018mtw}.}
  \label{tab:datasets}
\end{table}

The full fit includes $n_\ch=7$ channels and $n_\res=3$ resonances, resulting in $(n_\ch^2+n_\ch)/2=28$ fit parameters for the background potential, $n_\res$ bare resonance masses and photon--resonance couplings, $n_\ch\times n_\res=21$ channel--resonance couplings, and $n_V\times 4=8$ parameters to include the isospin-breaking contributions from $V=\omega,\phi$. This leads to a total of $63$ fit parameters ($72$ in fit variants with $n_\res=4$ resonances that we also considered), and the optimization in such a large model space entails a number of challenges.

Most importantly, the high-dimensional and non-convex optimization landscape displays multiple local minima, which we avoid by combining two complementary minimization strategies: a gradient-based minimizer~\cite{James:1975dr,iminuit} for efficient local descent, and a global optimizer based on the differential evolution algorithm~\cite{Storn1997,VERMA2026131451,Virtanen:2019joe} for broad exploration of the parameter space. Second, the large number of free parameters poses the risk of overfitting. To avoid such an overfit solution, we restrict the main analysis to the three resonances $\rho$, $\rho'$, $\rho''$ expected in the energy region of interest, and only introduce an additional resonance to verify the stability of these results. The fit can still produce
 spurious narrow resonances as fitting artifacts whenever allowed by the binning of the data. Such unphysical structures are filtered by a post-processing step
 that rejects
 curves with excessively large derivatives in the cross section. Finally, the expected asymptotic behavior of the pion VFF $\simeq 1/s$ at large $s$~\cite{Chernyak:1977as,Chernyak:1980dj,Efremov:1978rn,Efremov:1979qk,Farrar:1979aw,Lepage:1979zb,Lepage:1980fj} is imposed as an additional constraint on the fit. For a detailed description of the fitting strategy and the variants studied to understand the fit performance we refer to Ref.~\cite{Chanturia:2026long}. Here, we consider the main outcomes for $n_\res=3$ resonances and full covariance matrices in the definition of the $\chi^2$ function. In all cases, the D'Agostini bias~\cite{DAgostini:1993arp, DAgostini:2000uvy} is averted via the iterative procedure from Ref.~\cite{Ball:2009qv}.

 The data included in the global fit are summarized in
Table~\ref{tab:datasets}. For a given fit, only one of the $\pi\pi$ data sets is considered, the objective being to assess whether the global fit indicates which of the high-precision $\pi\pi$ data sets exhibits better consistency with the inelastic data. To impose the stringent constraints that arise from elastic $\pi\pi$ scattering via Roy equations~\cite{Roy:1971tc,Ananthanarayan:2000ht,Caprini:2011ky}, we impose the $\pi\pi$ $P$-wave phase shifts $\delta^1_1$ from Refs.~\cite{Colangelo:2018mtw,Colangelo:2022prz,Stoffer:2023gba} by an additional penalty in the $\chi^2$ function, in analogy to the Eidelman--\L{}ukaszuk bound~\cite{Lukaszuk:1973jd,Eidelman:2003uh} in Ref.~\cite{Colangelo:2018mtw}, and likewise constrain the $\omega$ mixing parameters to those found in the dedicated dispersive analyses of $e^+e^-\to\pi^+\pi^-$. Finally, the form-factor normalizations that can be determined from the $\rho\to\eta\gamma$ and $K^*\to K\gamma$ decay widths are imposed as additional constraints.

\begin{figure*}[t!]
	\centering
	\includegraphics[width=\linewidth]{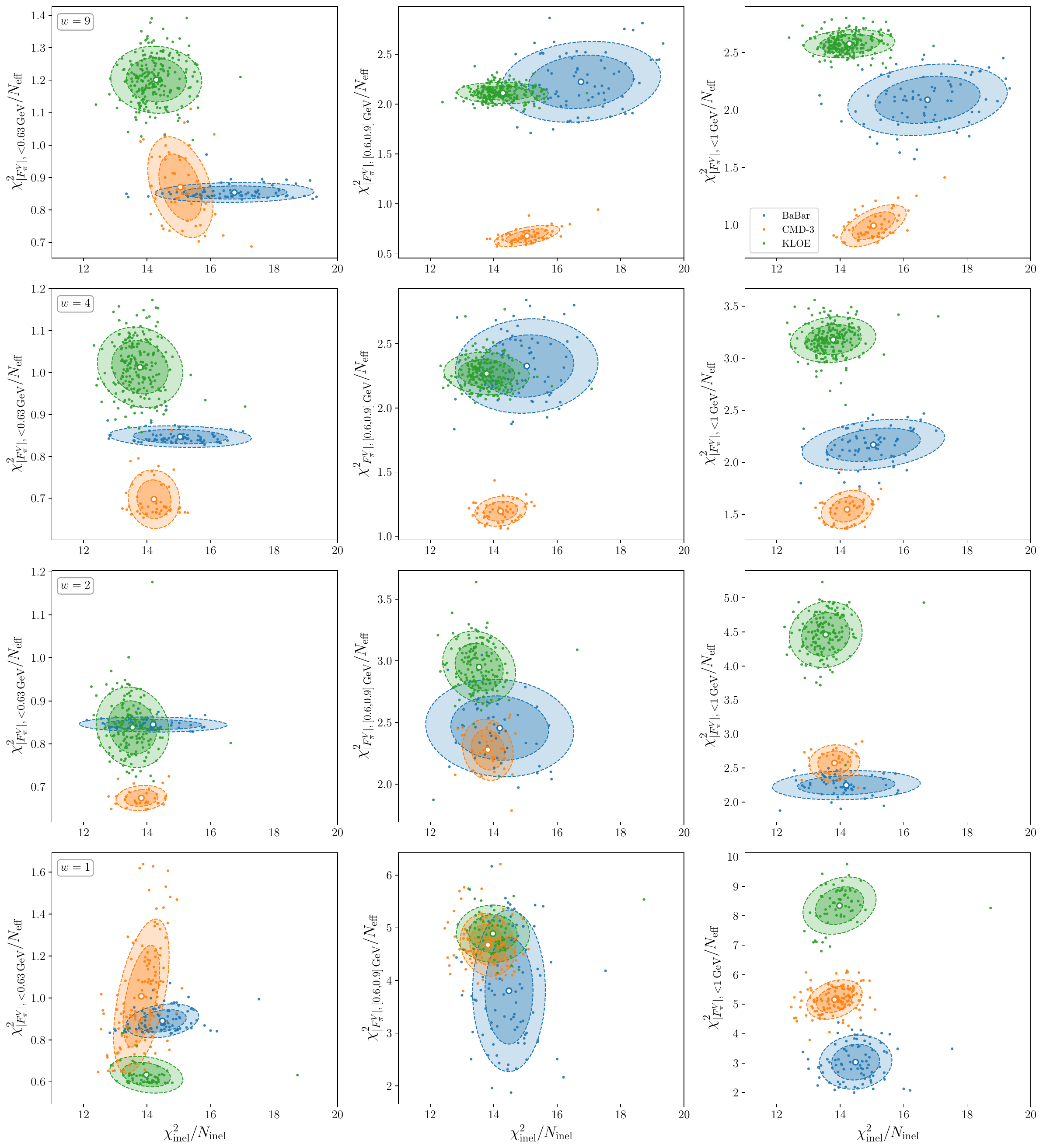}
	\caption{$\chi^2$ distributions for $\pi\pi$
	(normalized to the effective number of degrees of freedom $N_\text{eff}$) vs.\ the contribution to the $\chi^2$ from the inelastic channels (normalized to the number of data points $N_\text{inel}$). The left column refers to the $\pi\pi$ data points in the threshold region ($\sqrt{s}<0.63\GeV$), the middle column to the $\rho$ peak ($\sqrt{s}\in[0.6,0.9]\GeV$), and the right column to the entire low-energy region ($\sqrt{s}<1\GeV$). The different rows indicate the trajectory of the ellipses when the weight of the $\pi\pi$ data is increased, from the equal-weight case $w=1$ (last row) up to a factor $w=9$ in the covariance matrix (first row). In all cases the
	ellipses refer to $39\%$ and $68\%$ confidence level, respectively, and the dots indicate the individual points in the fit ensembles for BaBar (blue), CMD-3 (orange), and KLOE (green).}
	\label{fig:2d_ellipses}
\end{figure*}

\section{Fit results}
\label{sec:fit_results}

As a consequence of the large number of fit parameters and data points, we find that a single best-fit curve, which might only feature a marginal improvement over adjacent solutions, does not provide a complete picture of the performance of our formalism. In particular, this concerns assessing the capabilities and limitations of the resulting parameterization of the pion VFF. Accordingly, we produced ensembles of a large number of accepted solutions that pass certain criteria ($\chi^2$ cut and absence of spurious resonance peaks),
enabling a better characterization of fit results by considering the outcome as a statistical distribution.
A detailed discussion of these fit results is provided in Ref.~\cite{Chanturia:2026long}, here, we focus on the main conclusions. First, we find that imposing the absence of LHCs already in the scattering matrix limits the accuracy that can be achieved in the data comparison. In particular, the $\pi\pi$ $P$-wave phase shift is only reproduced to a satisfactory degree in the vicinity of the $\rho$ resonance, while deficiencies occur in the low-energy region. This is expected, since the phase-shift input derives from a full Roy-equation
analysis~\cite{Roy:1971tc,Ananthanarayan:2000ht,Caprini:2011ky,Colangelo:2018mtw,Stoffer:2023gba} that includes LHCs, so that some additional features besides the dominant resonance
may not be resolved. This effect is common to all $\pi\pi$ data sets, and we therefore discard this contribution to the $\chi^2$ in the following comparison.

Second, we observe that fits with equal weight to all data sets tend to prioritize modest improvements in some inelastic channels over a satisfactory description of the pion VFF itself, both because the combined number of data points in the inelastic channels $N_\text{inel}$ by far exceeds the one in the $\pi\pi$ channel and because at the current level of precision permitted by our parameterization of the scattering amplitude not all features of all channels can be described simultaneously. To test the robustness of our conclusions, we therefore consider fit variants in which the relative weight of the pion VFF is increased by a factor $w$ in the covariance matrix (corresponding to uncertainties reduced by a factor $\sqrt{w}$), from equal-weight fits with $w=1$ up to $w=9$. We observe that already a modest increase to $w=2$ yields a marked improvement in the $\chi^2$ contribution associated with the pion VFF; see Fig.~\ref{fig:2d_ellipses}.

Based on these observations, we conclude that the consistency of the three high-precision $\pi\pi$ data sets with the inelastic data is best assessed in terms of two-dimensional $\chi^2$ distributions, i.e., the $\pi\pi$ contribution in a given energy window against the contribution of the inelastic channels to the $\chi^2$. While the latter can simply be normalized to $N_\text{inel}$, we need to normalize the $\pi\pi$ contribution to the effective number of degrees of freedom $N_\text{eff}$, to ensure a fair comparison given the different number of data points in each $\pi\pi$ data set. $N_\text{eff}$ is determined by fitting a $\chi^2$ distribution to histograms obtained by a
bootstrap procedure; see Ref.~\cite{Chanturia:2026long} for details.

Figure~\ref{fig:2d_ellipses} shows these distributions
decomposed into the threshold region ($\sqrt{s}<0.63\GeV$), the $\rho$ peak ($\sqrt{s}\in[0.6,0.9]\GeV$), and the entire low-energy region ($\sqrt{s}<1\GeV$); in each case  
for fits with weight $w\in\{9,4,2,1\}$ to be able to follow the corresponding trajectory of the respective ellipses. From these trajectories, we see that for CMD-3 and KLOE by far most of the improvement in the pion VFF materializes already for $w=2$, with further improvements when increasing the weight up to $w=9$, which are compensated by a moderate increase in the $\chi^2$ for the inelastic channels. While the main behavior is driven by the data around the $\rho$ resonance, the threshold region proves less stable in these global fits, e.g., in the case of KLOE the description of the pion VFF therein even becomes worse for increased $w$.

\begin{figure*}[t!]
	\centering
	\includegraphics[width=\linewidth]{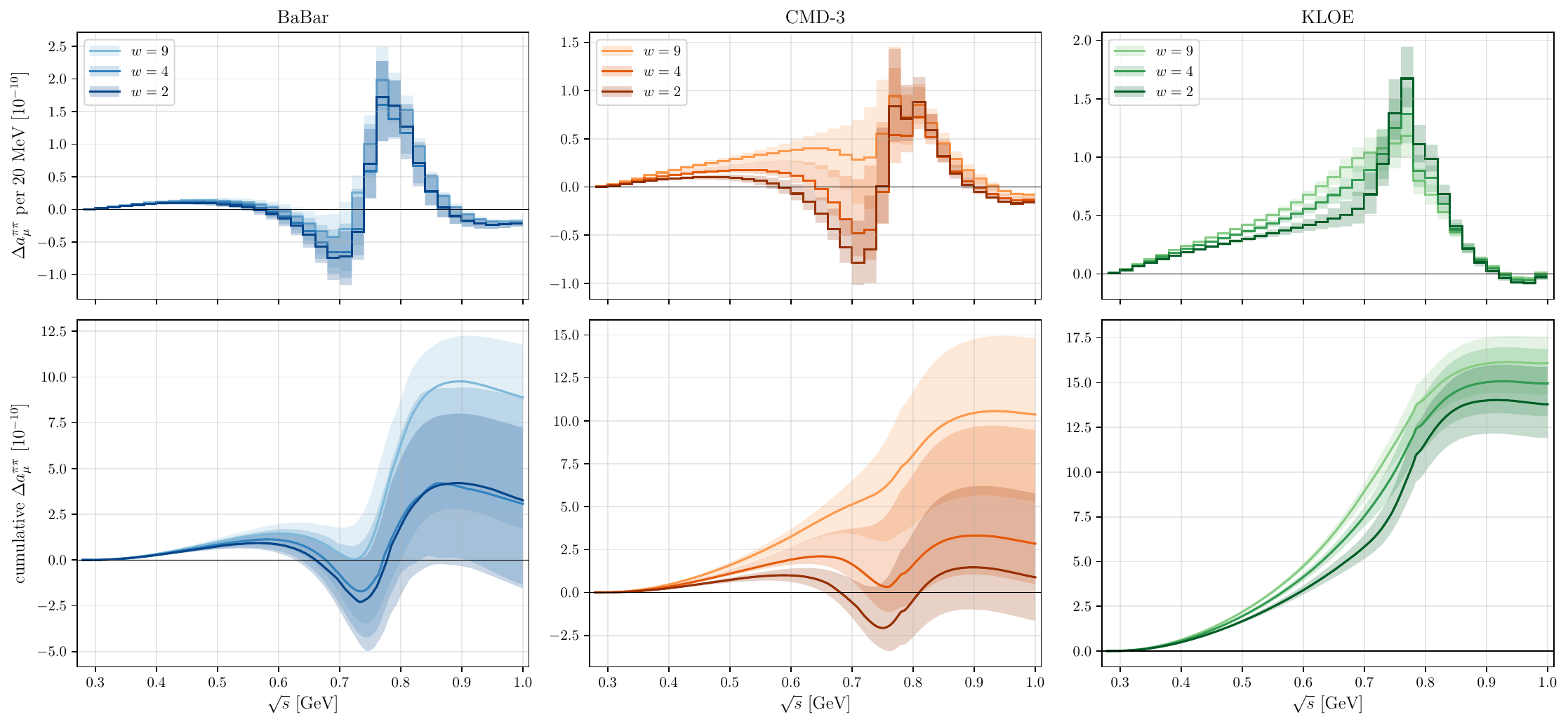}
	\caption{Changes in $a_\mu^{\pi\pi}$ in the $w\in\{2,4,9\}$ fits for BaBar (left), CMD-3 (middle), and KLOE (right), compared to Ref.~\cite{Stoffer:2023gba}. The upper panel shows the changes in bins of $20\MeV$ intervals, the lower panel the cumulative changes as a function of the upper integration cutoff in Eq.~\eqref{eq:hvp-dr}. In each case, the central curves for the fits are accompanied by $1\sigma$ error bands derived from the respective fit ensemble.}
	\label{fig:amu_Lambda}
\end{figure*}

Regarding the hierarchy of the three $\pi\pi$ data sets, Fig.~\ref{fig:2d_ellipses} reveals an interesting pattern as a function of $w$. Since the relative differences in the $\chi^2$ from the inelastic channels are minor, to first approximation it suffices to concentrate on the vertical movement.
For the equal-weight case, the BaBar data set performs best, followed by CMD-3 and KLOE, with the latter two almost indistinguishable in the $\rho$ peak. However, for BaBar the improvement for increasing $w$ is far less pronounced than for CMD-3 and KLOE, so that the hierarchy changes already for $w=2$ and for $w=9$ a clear advantage for CMD-3 has emerged. In fact, the CMD-3 data set is the only one for which, albeit with an increased $\pi\pi$ weight, we find a statistically acceptable description. In Ref.~\cite{Chanturia:2026long}, the origin for this behavior is traced back to the structure of the covariance matrix,  including explicit comparisons to fit variants in which only the diagonal entries of the covariance matrices are kept.
In the case of BaBar, the correlation matrix happens to include a large number of modes with eigenvalues larger than one, which enables the fit to tolerate tensions between the pion VFF and the inelastic data much better than for CMD-3 or KLOE, leading to a better performance in the equal-weight case, but also much less improvement when emphasizing the pion VFF. Of course, the role of correlations in global HVP analyses has been an important subject of discussion for a long time; see, e.g., Refs.~\cite{Davier:2017zfy,Keshavarzi:2018mgv,Davier:2019can,Keshavarzi:2019abf,Keshavarzi:2026xwi}.
We find that also for the assessment of the consistency with inelastic data correlations in the $\pi\pi$ data sets need to be carefully taken into account.

Overall, no clear conclusion can be drawn
for the equal-weight fits, since in all cases, including BaBar, the description of the pion VFF is not sufficiently accurate. For increased weight $w$, however, a clearer picture emerges, e.g., large deviations in the pion VFF in the range $\sqrt{s}\in[0.9,1.0]\GeV$ that are responsible for a substantial part of the $\pi\pi$ contribution to the $\chi^2$ in the equal-weight case largely disappear already for $w=2$. In those fits variants that lead to a reasonable description of the pion VFF, $w\in\{2,4,9\}$, the CMD-3 data appear best compatible with the inelastic constraints, with $\chi^2$ ellipses that in the $w=9$ fits ($\rho$ peak and entire low-energy region) are separated from BaBar and KLOE by more than $ 4\sigma$ and $7\sigma$, respectively. Since, at present, this level of discrimination can only be achieved by artificially increasing the weight of the pion VFF in the global fit, these conclusions need to be corroborated by an improved formalism that includes LHCs, but we take the pattern shown in Fig.~\ref{fig:2d_ellipses} as first evidence that inelastic data favor the CMD-3 $\pi\pi$ data set.

\begin{figure*}[t!]
	\centering
	\includegraphics[width=\linewidth]{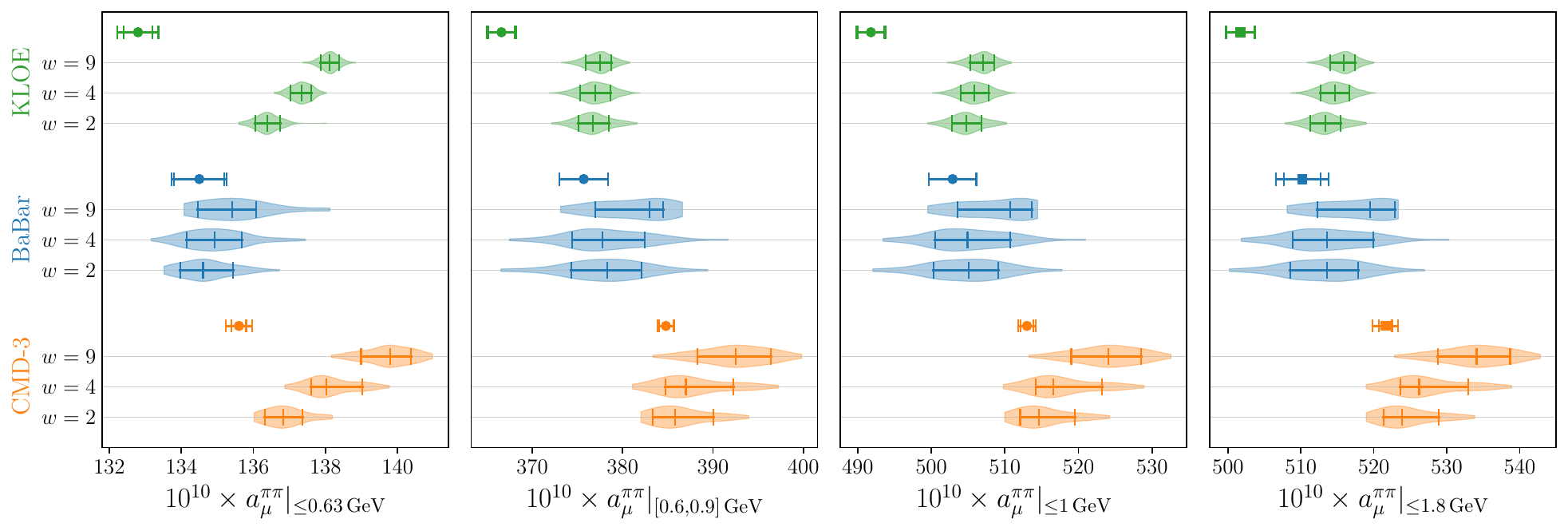}
	\caption{$a_\mu^{\pi\pi}$ in the different energy regions for the fit ensembles with $w\in\{9,4,2\}$, in comparison to the values of the dispersive fit from Ref.~\cite{Leplumey:2025kvv}, which only uses input from the $\pi\pi$ channel (the circles refer to the ``constrained fit,'' which excludes zeros in the pion VFF; the squares to the ``hybrid fit,'' which allows an extension into the inelastic region, but requires input for $|F_\pi^V|$).}
	\label{fig:amu_HVP}
\end{figure*}

\section{Consequences for hadronic vacuum polarization}
\label{sec:amu}

Based on the fit results described in the previous section, we can further assess the implications for the $\pi\pi$ contribution to the LO HVP integral~\eqref{eq:hvp-dr}, $a_\mu^{\pi\pi}\equiv a_\mu^\text{HVP,\, LO}[\pi\pi]$. As reference point we consider the dispersive fits from Ref.~\cite{Stoffer:2023gba}, in comparison to which Fig.~\ref{fig:amu_Lambda} shows the changes either in bins of $20\MeV$ (upper panel) or cumulative as a function of the upper integration limit (lower panel). We restrict the analysis to fits with $w\in\{9,4,2\}$, given that, as argued above, the equal-weight fits simply do not permit a sufficiently accurate description of the pion VFF for the comparison to be meaningful.

Figure~\ref{fig:amu_Lambda} quantifies the resulting impact of inelastic data on $a_\mu^{\pi\pi}$, by expressing the changes relative to the dispersive fits from Ref.~\cite{Stoffer:2023gba}.  The underlying formalism~\cite{Colangelo:2018mtw,Colangelo:2022prz} exclusively implements constraints within the $\pi\pi$ sector, while expanding inelastic effects into a conformal polynomial, so that the corresponding changes indicate the pulls when attempting a simultaneous description together with the inelastic data. For CMD-3 and BaBar we observe a similar pattern, with some upward pull in the threshold region, a negative shift just before the $\rho$ peak, and again a positive pull thereafter, resulting in a net positive change, albeit consistent with zero within the sizable uncertainties derived from the fit ensembles. In these cases, a conclusive statement would again require improvements in the formalism to reduce these variances. In the case of KLOE, however, we observe a sizable upward pull throughout the entire low-energy region that is robust across all fit variants. This trend constitutes by far the most significant effect we observe in this comparison, about $5\sigma$ when considering the spread across $w\in\{9,4,2\}$ and the fit ensembles.

The resulting HVP contributions are summarized in Fig.~\ref{fig:amu_HVP}, in comparison to the constrained dispersive fits from Ref.~\cite{Leplumey:2025kvv} where applicable and to the hybrid fit for the full energy range up to $1.8\GeV$. This figure reinforces the main conclusion from Fig.~\ref{fig:amu_Lambda}: for BaBar and CMD-3 there is some indication for an upward pull, but consistent with zero within uncertainties, while for KLOE a significant effect remains.

\section{Conclusions and outlook}
\label{sec:conclusions}

In this Letter we presented a coupled-channel framework that allows one to study the consistency of $e^+e^-\to\pi^+\pi^-$ data sets with data on the inelastic channels $e^+e^-\to\big\{4\pi, K \bar K, \eta\pi\pi, \pi K\bar K\big\}$. Based on a thorough analysis of the performance of the formalism and optimization of fitting strategies presented in detail in Ref.~\cite{Chanturia:2026long}, we developed a strategy to assess the differences in the quality of the simultaneous description of $\pi\pi$ and inelastic data, in terms of two-dimensional $\chi^2$ distributions. Our main conclusion can be summarized in such a way that inelastic data imply a preference for a larger $e^+e^-\to\pi^+\pi^-$ cross section, with evidence derived from the quality of combined fits and pulls in the resulting HVP integrals; see Figs.~\ref{fig:2d_ellipses} and~\ref{fig:amu_Lambda} for the main results.

A key limitation of our current implementation concerns the absence of LHCs in the scattering amplitude, resulting in deficiencies in reproducing the $\pi\pi$ $P$-wave phase shift and limiting the accuracy of the data description. A natural next step therefore concerns an extended parameterization including LHCs, together with a coupled-channel MO problem to derive the corresponding form factors in a consistent manner. In addition, refinements in the $4\pi$ channel, regarding the interference patterns of the different
charge states, could improve the phenomenology in this channel.

So far, we concentrated the analysis on the $\pi\pi$ channel in the critical region below $1\GeV$, but we observe that our fits tend to
produce additional curvature above the $\phi(1020)$ resonance compared to fits without inelastic input. This behavior suggests that these additional contributions arise
from non-trivial resonance interference in the context of the multi-channel system, and the comparison to forthcoming data by BaBar~\cite{BaBar:2026pic,BaBar:2026jzp}, CMD-3~\cite{Logashenko:2026}, and BESIII~\cite{Aliberti:2026}
should allow one to better constrain this energy region and thereby sharpen the comparison presented in this Letter.

\section*{Acknowledgments}

We thank Hannah Sch\"afer for comments on the manuscript.
The authors gratefully acknowledge access to the Marvin cluster of the University of Bonn, as well as computing time on the supercomputer JURECA~\cite{JURECA} at Forschungszentrum J\"ulich under Grant No.~cjikp03, provided by Andreas Nogga.
This work is supported in part 
 by the MKW NRW under the funding code NW21-024-A,
 by the Konrad-Adenauer-Stiftung e.V.\ with funds from the BMBF,
 by the Volkswagenstiftung (Grant No.~93562), 
 by the cluster of excellence ``Color meets Flavor'' under Germany's Excellence Strategy -- EXC 3107 -- Project-ID 533766364,
 and by the Swiss National Science Foundation (Project No.\ TMCG-2\_213690).
We acknowledge the use of Claude (Anthropic) to help write the code for some of the figures and for minor work on our analysis code. All AI-assisted code and the resulting figures were checked by the authors.

\bibliographystyle{apsrev4-1_mod}
\balance
\biboptions{sort&compress}
\bibliography{refs}

\end{document}